\documentclass[reprint,aps,pra,superscriptaddress,nofootinbib,longbibliography,floatfix]{revtex4-2}
\usepackage[utf8]{inputenc}
\usepackage{amsmath,amssymb,amsfonts,amsthm,mathtools}
\usepackage{bm}
\usepackage{graphicx}
\usepackage{xcolor}
\usepackage{placeins}
\usepackage{booktabs}
\definecolor{QSTLink}{HTML}{175581}
\usepackage[colorlinks=true,allcolors=QSTLink]{hyperref}
\usepackage[all]{hypcap}
\makeatletter
\let\QST@original@citexnum\NAT@citexnum
\def\NAT@citexnum[#1][#2]#3{%
  \@tempcnta\z@
  \@for\QST@citekey:=#3\do{\advance\@tempcnta\@ne}%
  \ifnum\@tempcnta>3\relax
    \def\NAT@cmprs{1}%
  \else
    \def\NAT@cmprs{0}%
  \fi
  \QST@original@citexnum[#1][#2]{#3}%
}
\makeatother
\graphicspath{{figures/}}
\newcommand{\funding}[1]{\section*{Funding}#1}
\newcommand{\data}[1]{\section*{Data availability}#1}

\newtheorem{theorem}{Theorem}
\newtheorem{proposition}{Proposition}

\newtheorem{lemma}{Lemma}
\newcommand{\D}{\mathcal{D}}
\newcommand{\F}{\mathcal{F}}
\newcommand{\I}{\mathcal{I}}
\newcommand{\A}{\mathcal{A}}
\newcommand{\R}{\mathcal{R}}
\newcommand{\Tr}{\operatorname{Tr}}

\newcommand{\sgn}{\operatorname{sgn}}
\hypersetup{pdftitle={Calibrated readouts of quantum imaginarity},pdfauthor={Meng-Li Guo, Peng Gao, Qi Wan, Bo Li, Shao-Ming Fei},pdfkeywords={quantum imaginarity; quantum measurement; detector calibration; noisy quantum circuits; finite-sample certification}}
\begin{document}
\raggedbottom
\title{Calibrated readouts of quantum imaginarity}
\author{Meng-Li Guo}
\email{guomengli2020@163.com}
\affiliation{School of Science, East China University of Technology, Nanchang 330006, China}
\author{Peng Gao}
\affiliation{School of Science, East China University of Technology, Nanchang 330006, China}
\author{Qi Wan}
\affiliation{School of Science, East China University of Technology, Nanchang 330006, China}
\author{Bo Li}
\email{libobeijing2008@163.com}
\affiliation{School of Computer and Computing Science, Hangzhou City University, Hangzhou 310015, China}
\author{Shao-Ming Fei}
\email{feishm@cnu.edu.cn}
\affiliation{School of Mathematical Sciences, Capital Normal University, Beijing 100048, China}

\begin{abstract}
Quantum imaginarity refers to the presence of nonzero imaginary entries in a state's density matrix in a fixed basis. A biased or misaligned binary detector can register a nonzero signal even for real states. We use finite counts from trusted real probes to bound the range of real-state responses. With a fixed phase reference, a detector that remains stable from calibration to target measurement, and independent shots with constant success probability within each setting, the distance between the target confidence interval and the calibrated background interval gives a lower confidence bound on imaginarity robustness. We propagate the probe intervals through the matrix reconstruction to bound the extreme eigenvalues of the real part of the detector observable and use the resulting error bound to plan shot allocation. Without ancillary inputs or an assumed detector model, the minimum probe set for exact identification of the real-state response in dimension $d$ consists of $d(d+1)/2$ real states spanning the real symmetric input operators. For two qubits, all ten can be separable. For $d\ge3$, every fixed selective completely positive trace-preserving readout with qubit output admits a pure state with maximal imaginarity robustness and zero output coherence. In two-qubit simulations, we compare direct parity readout with parity encoded in a qubit pointer. In stress tests of the pointer, an unmodelled detector term causes false certification with two probes. Accounting for bounded probe preparation error or detector drift reduces false certification and lowers the certification bounds for the nonreal target.

\end{abstract}

\maketitle

\section{Introduction}
Reliable measurements must distinguish properties of a system from responses introduced by the apparatus. A reproducible signal may arise from detector error, while a null signal may reflect limited sensitivity. These distinctions determine what measurement data can establish about a prepared quantum state.

We address this problem for quantum imaginarity~\cite{Hickey2018,Wu2021PRA}. Quantum states are described by density matrices, whose entries can be complex numbers. In a specified basis, a real state has only real matrix entries; imaginarity quantifies the nonreal part. The basis and phase reference are part of this definition, as they are for related descriptions of coherence and asymmetry~\cite{Baumgratz2014,Streltsov2017,Bartlett2007,Marvian2014,Ahnefeld2026}. Real states can still possess coherence or entanglement. An interference signal alone therefore does not establish imaginarity.

Resource-theoretic work has developed measures and state-conversion rules for imaginarity and identified applications in quantum information processing~\cite{Wu2021PRL,Wu2021PRA,Wu2024Distributed,Chen2023,Guo2025,Du2025,Tian2025}. Detection schemes use observable expectations or statistics of measurement outcomes~\cite{LiTan2025,Liang2025,Fernandes2024,Chakrabarty2026}. At the level of operations, related work studies coherence detection and the imaginarity of quantum channels~\cite{Theurer2019,WuWu2026,TianSun2026Channels}. We use imaginarity robustness~\cite{Wu2021PRA,LiHua2023,ZhangLi2025,LiangWitness2026}. For a known detector observable, the extreme eigenvalues of its real part delimit the response of real states. Its real-part spectral norm gives a symmetric bound on the same response~\cite{LiangWitness2026,XieSpectral2026}. Here the detector observable is unknown, and those endpoints must be inferred from probe measurements.
\begin{figure*}[t]
	\centering
	\includegraphics[width=0.9\textwidth]{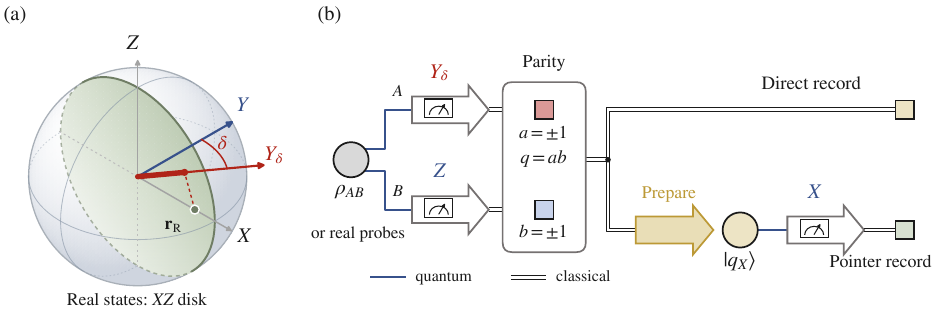}
	\caption{\textcolor{black}{Physical origin and calibration of a false imaginarity signal. (a) Real qubit states occupy the $XZ$ disk. An ideal $Y$ analyzer is insensitive to them, whereas a tilt toward $X$ produces a real-state response. The tilt is exaggerated for clarity. (b) Local outcomes from a target or a trusted real probe give the parity record used for direct certification or conditional qubit-pointer preparation. The pointer noise channels are omitted from the diagram.}}
	\label{fig:certification-overview}
\end{figure*}

A misaligned analyzer for a qubit, a two-level quantum system, illustrates the difficulty. In the Bloch-ball picture, which represents a qubit state as a point in a ball, real states occupy the $XZ$ disk. An ideal $Y$ measurement has zero mean on this disk. A tilt towards $X$ allows real states to generate a response. The same error affects a two-qubit $Y\otimes Z$ measurement by introducing an unwanted $X\otimes Z$ contribution. We use known real states as calibration inputs: any response from these states is background that must be accounted for before interpreting the target signal.

We estimate the real-state response of a fixed binary detector from trusted real probes. For the complete probe set, each basis state gives a diagonal matrix element and each real pair superposition gives access to an off-diagonal element. The same basis-probe mean estimate enters several off-diagonal estimates, so we propagate each probe confidence interval through the matrix reconstruction before bounding the eigenvalues. We then compare the resulting background range with the target interval. A gap between the two intervals certifies a minimum amount of imaginarity at the stated confidence level.

Detector tomography supplies the spanning criterion~\cite{Lundeen2009}. Without an assumed detector model or ancillary inputs, $d(d+1)/2$ independent real probes identify the real-state response. We construct a detector that gives zero mean on every probe in an incomplete set yet attains the largest possible absolute response on another real input. A separate construction concerns sensitivity. For any fixed selective qubit-output readout in $d\ge3$, a pure state of maximal imaginarity can give no transverse signal. For a specified target, the established optimal witness can instead be implemented by measuring a binary observable and encoding its outcome in a qubit.

We compare direct parity readout with parity encoded in a qubit pointer. For these two paths, we compare complete calibration with calibration of the two-parameter real response, then vary the detector model, probe preparations and timing between calibration and target measurements one at a time. We work in complex quantum mechanics with specified phase references. Tests of real Hilbert-space formulations~\cite{Renou2021,Chen2022,Li2022,Barrios2026} and self-testing of complex measurements~\cite{Li2025SelfTesting} address different questions.

\section{Selective readouts}
\label{sec:certification_identity}
\begin{figure*}[t]
\centering
\includegraphics[width=0.85\textwidth]{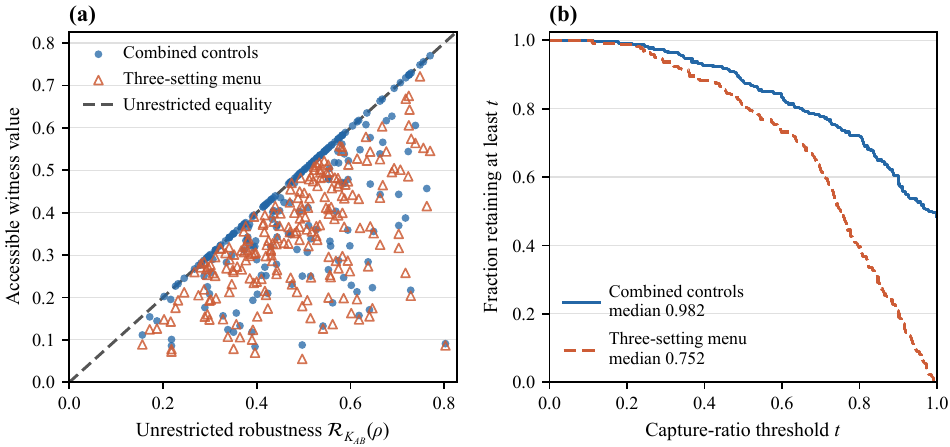}
\caption{Measurement restrictions leave imaginary components inaccessible. For 220 Hilbert--Schmidt random two-qubit states, a fixed menu of three observables is compared with access to any normalized combination in their span. (a) Accessible responses versus the full state robustness. The diagonal marks a response equal to the full robustness. (b) Fraction of the same states retaining at least a fraction $t$ of the robustness. The mathematical definitions of $\mathcal G_3$ and $\mathsf S_3$, the synthesis assumption, and the sampling procedure are given in appendix~\ref{app:restricted_imperfect}. The comparison uses exact expectation values and assumes known target responses.}
\label{fig:restriction-ensemble}
\end{figure*}

Fix the basis and phase reference of a $d$-dimensional input before collecting target data. Let $\Theta$ denote complex conjugation in that reference, with $\Theta^2=I$, and write $T_\Theta(M)=\Theta M\Theta^\dagger$. A state is real when $T_\Theta(\rho)=\rho$; denote these states by $\F_\Theta$. The established imaginarity robustness is $\R_\Theta(\rho)=\tfrac12\|\rho-T_\Theta(\rho)\|_1$~\cite{Wu2021PRA}, measuring the difference between the state and its conjugate. For a qubit with Bloch vector $(r_x,r_y,r_z)$, it equals $|r_y|$. A real state may nevertheless have $r_x\ne0$ and hence coherence in the computational basis. Coherence and imaginarity therefore need different tests.
Fig.~\ref{fig:certification-overview}(a) shows the calibration problem geometrically. An analyzer tilted by $\delta$ from $Y$ towards $X$ measures
\begin{equation*}
\langle Y_\delta\rangle=r_y\cos\delta+r_x\sin\delta.
\end{equation*}
The first term is the desired response; the second can be present for a real input. To interpret an approximate $Y$ measurement, we must bound this unwanted contribution. Measurements of known real probes supply the necessary information.

A two-qubit implementation measures $Y$ on Alice's input and $Z$ on Bob's. With outcomes $a,b\in\{+1,-1\}$, their product, or parity, $q=ab$ has mean $\langle Y\otimes Z\rangle$. Recording $q$ implements the binary measurement of this correlation without an entangling measurement. Alternatively, a classical controller prepares $|q_X\rangle=(|0\rangle+q|1\rangle)/\sqrt2$. The ideal pointer state is
$\tau_{\rm p}=\tfrac12\bigl[I+\langle Y\otimes Z\rangle X\bigr]$.
Its output-$X$ mean reproduces the parity mean. Its coherence, $C_R^{(2)}(\tau_{\rm p})=|\langle Y\otimes Z\rangle|$, is the qubit coherence robustness~\cite{Napoli2016,Piani2016}. \textcolor{black}{An ideal measurement of pointer $X$ returns the bit used to prepare the qubit. This encoding is useful when a later operation accepts a qubit as its input. The parity record already supplies the full binary statistics for certification.}

We now describe which readouts exclude a signal from real inputs. Fix the output incoherent basis independently of the input reference. A physical quantum channel, described by a completely positive trace-preserving (CPTP) map, is selective if every real input gives an output diagonal in that basis. Let $\A_\Theta$ denote the selective maps with qubit output. This condition differs from imaginarity-breaking terminology~\cite{Xie2026Breaking}. For a qubit state $\tau$, the coherence robustness is
\begin{equation*}
C_R^{(2)}(\tau)=\sqrt{[\Tr(X\tau)]^2+[\Tr(Y\tau)]^2}.
\end{equation*}
Selectivity requires both transverse components, the output means along the two axes above, to vanish for every real input. A Hermitian operator $G$ is $\Theta$-odd when $T_\Theta(G)=-G$: conjugation reverses its sign. Its expectation is therefore zero on real states. Odd Hermitian contractions, satisfying $\|G\|_\infty\le1$, form the witness class $\mathcal W_\Theta$. We use $\|\cdot\|_\infty$ for the operator norm (the largest singular value), which equals the largest absolute eigenvalue for a Hermitian operator. A Hermitian contraction $G$ defines a two-outcome measurement with effects $(I_d\pm G)/2$.

The next theorem identifies which input properties a selective output measures and when two proposed responses can come from one physical channel. The adjoint map $\Lambda^\dagger$ expresses an output measurement as an equivalent observable on the input.

\begin{theorem}
\label{thm:heisenberg_characterization}
A CPTP qubit-output map $\Lambda$ is $\Theta$-selective exactly when $B_X=\Lambda^\dagger(X)$ and $B_Y=\Lambda^\dagger(Y)$ are $\Theta$-odd. In that case $B_\varphi=\cos\varphi B_X+\sin\varphi B_Y$ is an odd Hermitian contraction, and
\begin{equation}
\begin{aligned}
C_R^{(2)}[\Lambda(\rho)]
&=\sqrt{[\Tr(B_X\rho)]^2+[\Tr(B_Y\rho)]^2}\\
&=\max\limits_{\varphi\in[0,2\pi)}\{\Tr(B_\varphi\rho)\}.
\end{aligned}
\label{eq:transverse_support}
\end{equation}
Conversely, an odd Hermitian pair $(B_X,B_Y)$ is realizable by such a map exactly when some Hermitian $B_Z$ satisfies
\begin{equation*}
\begin{pmatrix}
I_d+B_Z&B_X+iB_Y\\
B_X-iB_Y&I_d-B_Z
\end{pmatrix}\ge0.
\end{equation*}
\end{theorem}
The proof is given in appendix~\ref{app:algebraic_readout}. The oddness condition removes all real-state contributions. The block-positivity condition ensures that the two output components describe one physical qubit. Bounding each component separately is insufficient: choosing $B_X=B_Y=Y$ would assign transverse coordinates $(1,1)$ to a $Y$ eigenstate, outside the Bloch disk.

\begin{figure*}[t]
	\centering
	\includegraphics[width=0.8\textwidth]{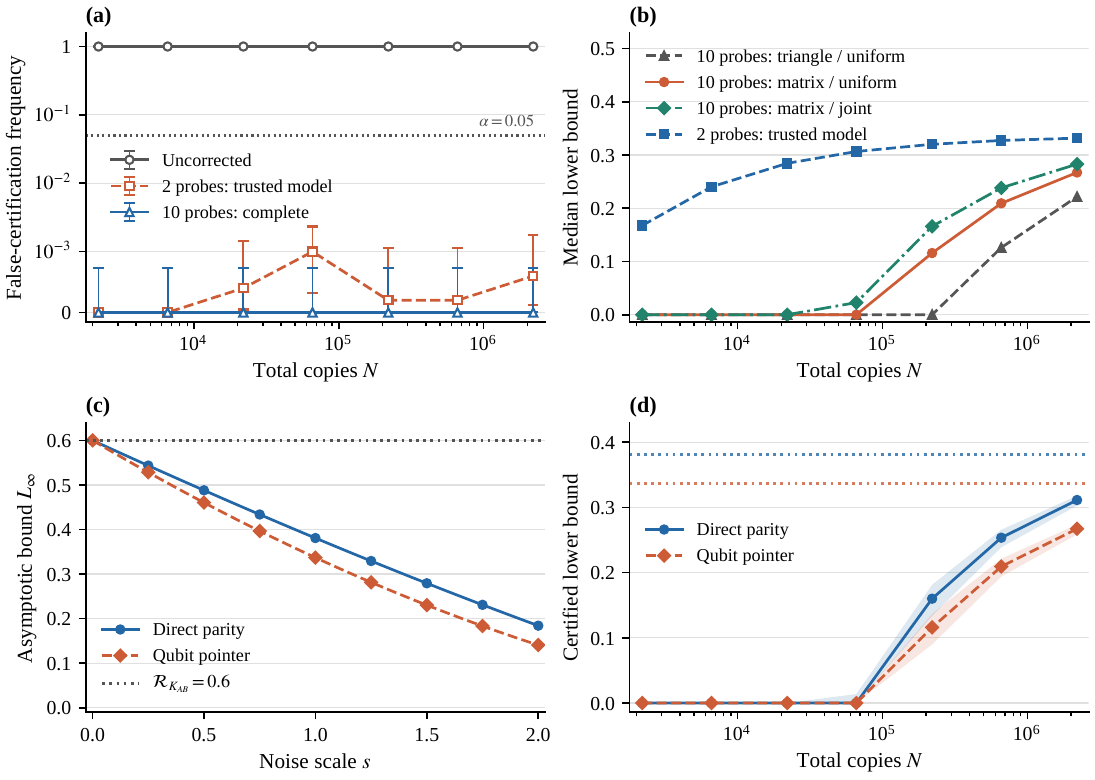}
	\caption{\textcolor{black}{Finite-sample calibration and certification in the nominal noise model. (a) False certification of the real control for the pointer at $s=1$. The complete method uses ten equally sampled probes and the matrix interval. The two-probe curve uses the trusted model. The uncorrected rule declares a signal when the target interval excludes zero, shown for the ten-probe allocation. Vertical bars are pointwise exact $95\%$ Monte Carlo intervals. The frequency axis is linear below $10^{-3}$ and logarithmic above it. (b) Median lower bounds for the pointer at $s=1$. The triangle and matrix estimates use the same uniform ten-probe counts. The joint design changes the allocation before sampling. The matched two-probe model is included as a benchmark. (c) Exact distance of the nonreal target's mean from the real-state response interval as the noise scale $s$ varies. (d) Lower bounds at $s=1$ using uniform ten-probe matrix calibration. Shaded bands give empirical $2.5$th--$97.5$th percentiles and dotted lines give exact limits. The finite-sample panels use 5000 repetitions per point. $N$ counts calibration and target input copies.}}
	\label{fig:calibration_controls}
\end{figure*}

For a known target, optimize over the selective readout class and define $\Gamma^R_{\Theta\to C}(\rho)=\sup\limits_{\Lambda\in\A_\Theta}\{C_R^{(2)}[\Lambda(\rho)]\}$. This capacity is the largest output coherence attainable for that target. The odd part $H_{\Theta,\rho}=[\rho-T_\Theta(\rho)]/2$ determines an optimal witness $G_{\Theta,\rho}=\sgn(H_{\Theta,\rho})$, with $\sgn(0)=0$. This robustness formula and its optimum over odd observables are established state-level results~\cite{Wu2021PRA,LiHua2023,ZhangLi2025,LiangWitness2026}. \textcolor{black}{The next theorem states the corresponding channel realization.}

\begin{theorem}
\label{thm:main_certification}
\label{cor:output_dimension_soundness}
For every input state and antiunitary involution $\Theta$,
$\Gamma^R_{\Theta\to C}(\rho)=\R_\Theta(\rho)$.
For $G\in\mathcal W_\Theta$, measuring $E_\pm^G=(I_d\pm G)/2$ and preparing $|\pm_X\rangle=(|0\rangle\pm|1\rangle)/\sqrt2$ gives the selective CPTP pointer
\begin{align}
\Lambda_G(A)=\tfrac12[\Tr(A)I_2+\Tr(GA)X],
\label{eq:pointer_channel}
\end{align}
whose signal is
\begin{equation*}
C_R^{(2)}[\Lambda_G(\rho)]=|\Tr(G\rho)|.
\end{equation*}
The choice $G=G_{\Theta,\rho}$ attains the capacity. More generally, for any finite output dimension $d'$ and any CPTP map that sends every real input to a state diagonal in the declared output basis,
\begin{equation*}
C_R^{(d')}[\Lambda(\rho)]\le\R_\Theta(\rho).
\end{equation*}
Here $C_R^{(d')}$ is the output coherence robustness.
\end{theorem}
Appendix~\ref{app:capacity_consequences} obtains this implementation from the known witness identity. The one-qubit conversion in~\cite{Guo2026} is a special case. Figure~\ref{fig:calibration_controls} compares the effect of retaining this record directly with measuring the encoded qubit after additional noise. If preliminary measurements are used to choose the witness, their copy cost and the uncertainty from this choice must enter the analysis.

The optimum in Theorem~\ref{thm:main_certification} allows the device to depend on the target. A single fixed readout has a different limitation.

\begin{theorem}
\label{thm:fixed_readout_blind}
\label{cor:fixed_readout_universality}
For $d\ge3$, every fixed selective CPTP qubit-output readout $\Lambda$ admits a pure state $\rho_*$ satisfying
\begin{equation*}
\R_\Theta(\rho_*)=1,
\qquad C_R^{(2)}[\Lambda(\rho_*)]=0.
\end{equation*}
For every $0<t<1$, the full-rank state $\rho_t=(1-t)I_d/d+t\rho_*$ has robustness $t$ and zero output coherence. For $d=2$, there exists a fixed selective readout that attains $\R_\Theta(\rho)$ for every input state $\rho$.
\end{theorem}

Within a three-dimensional real input subspace, there are three independent imaginary directions. The output qubit measures only two transverse components, so at least one imaginary direction gives no signal. The paired eigenvalues along that direction yield a pure state orthogonal to its conjugate, hence with maximal imaginarity robustness. Appendix~\ref{app:capacity_consequences} gives the explicit state and proves Theorem~\ref{thm:fixed_readout_blind}, including the full-rank and single-qubit cases.

The blind state depends on the chosen device, and the claim concerns transverse coherence rather than every output observable. Changing the measurement can reveal a component that the original setting missed. Theorem~\ref{thm:heisenberg_characterization} additionally constrains which response pairs can be realized by one channel.

A device with limited measurement controls may reveal still less of the input imaginarity. Let $\mathsf S$ be a real subspace of Hermitian $\Theta$-odd operators, and suppose that every contraction in $\mathsf S$ can be synthesized together with its pointer channel. Denote by $\Gamma^{R,\mathsf S}_{\Theta\to C}$ the capacity when both input observables corresponding to the output transverse components lie in $\mathsf S$.

\begin{proposition}
\label{prop:restricted_subspace_capacity}
For every state $\rho$,
\begin{equation*}
\Gamma^{R,\mathsf S}_{\Theta\to C}(\rho)
=\max\limits_{G\in\mathsf S\cap\mathcal W_\Theta}\{|\Tr(G\rho)|\}.
\end{equation*}
\end{proposition}
The proof and a semidefinite formulation are in appendix~\ref{app:restricted_imperfect}. A nonempty finite menu $\mathcal G\subseteq\mathcal W_\Theta$ instead permits the response $\max\limits_{G\in\mathcal G}\{|\Tr(G\rho)|\}$. Randomly choosing among these pointers cannot improve on the best available response. Reaching the subspace optimum requires the stated ability to implement every contraction in that subspace.

Fig.~\ref{fig:restriction-ensemble} illustrates the control restriction for two-qubit states. We compare selecting one of $I\otimes Y$, $Y\otimes X$, and $Y\otimes Z$ with synthesizing a normalized linear combination of the same observables. If their expectation values are $g_1,g_2,g_3$, the best single-setting response is $\max\limits_{k\in\{1,2,3\}}\{|g_k|\}$, whereas the combined response can reach $\sqrt{g_1^2+g_2^2+g_3^2}$. These values assume known target responses and show what the controls can achieve; selecting a setting from finite data has an additional cost.

The mean captured fraction over the 220 states is $0.708$ for the menu and $0.842$ for the synthesizable subspace. The menu value is smaller for every sampled state. Thus, combining measurement directions reveals more of these states' imaginarity. Neither family necessarily detects every input, and learning the best direction still requires measurement trials.

\section{Calibration and noise}
\label{sec:practical}
\label{sec:noisy_circuit}
\label{sec:calibration_noise}

\subsection{Calibration and certification}
\label{sec:real_state_calibration}
An imperfect device may respond even to real inputs. For an arbitrary CPTP qubit-output readout $\Lambda$, we therefore first bound the largest such response. Define this background, or transverse leakage, by $\epsilon_\Lambda=\sup\limits_{\sigma\in\F_\Theta}\{C_R^{(2)}[\Lambda(\sigma)]\}$, and use $[u]_+=\max\{u,0\}$ to set negative bounds to zero.

\begin{proposition}
\label{prop:leakage_bound}
Every input state satisfies
\begin{equation}
\begin{aligned}
\R_\Theta(\rho)&\ge[C_R^{(2)}[\Lambda(\rho)]-\epsilon_\Lambda]_+.
\end{aligned}
\label{eq:leakage_bound}
\end{equation}
For a fixed output direction $X_\varphi=\cos\varphi X+\sin\varphi Y$, let $A_\varphi=\Lambda^\dagger(X_\varphi)$ and $\epsilon_{\Lambda,\varphi}=\sup\limits_{\sigma\in\F_\Theta}\{|\Tr(A_\varphi\sigma)|\}$. Then
\begin{equation}
\R_\Theta(\rho)\ge[|\Tr(A_\varphi\rho)|-\epsilon_{\Lambda,\varphi}]_+.
\label{eq:quadrature_leakage_bound}
\end{equation}
\end{proposition}
The proof in appendix~\ref{app:restricted_imperfect} bounds the response to the imaginary part of the input. The norm bound applies to both transverse quadratures together. For a single binary setting, keeping the sign of the target mean allows us to compare it with the appropriate endpoint of the real-state response.

For a fixed binary detector, let $\mu(\rho)=\Tr(A\rho)$, with $A$ the effective Hermitian contraction including feedback and outcome assignment. For the pointer we fix the output measurement at $X$. On a real input, only $A_+=[A+T_\Theta(A)]/2$ contributes. Since $A_+$ is real symmetric in the chosen reference, real eigenstates attain the extreme means $m_A=\lambda_{\min}(A_+)$ and $M_A=\lambda_{\max}(A_+)$. Convex mixtures of these states fill $[m_A,M_A]$. Equation~\eqref{eq:quadrature_leakage_bound} replaces this interval by a symmetric one of radius $\max\{|m_A|,|M_A|\}$. For example, an offset toward negative outcomes can extend the interval's lower end while leaving its upper end below that symmetric radius. A positive target is then better tested against the upper end~\cite{LiangWitness2026}.

We send the probes and target through the same fixed setting on separate trials. Counts on the probes give an outer interval $[m^{\rm L},M^{\rm U}]$ for the real-state range. Target counts give $I_{\rm tar}=[\ell_{\rm tar},u_{\rm tar}]$ for the target mean.

\begin{proposition}
\label{prop:finite_data_validity}
Fix the readout, reference frames, settings, shot counts and failure budgets before the final outcomes. Suppose $I_{\rm tar}$ covers $\mu(\rho)$ with failure probability at most $\alpha_{\rm obs}$, and $[m^{\rm L},M^{\rm U}]$ contains $[m_A,M_A]$ with failure probability at most $\alpha_{\rm cal}$. If $\alpha_{\rm obs}+\alpha_{\rm cal}<1$, then
\begin{equation}
\widehat L_X=\max\{0,\ell_{\rm tar}-M^{\rm U},m^{\rm L}-u_{\rm tar}\}
\label{eq:physical_certificate}
\end{equation}
is a lower confidence bound on $\R_\Theta(\rho)$ at level $1-\alpha_{\rm obs}-\alpha_{\rm cal}$. For prespecified targets sharing one calibration, the same guarantee holds simultaneously if their target intervals have joint failure probability at most $\alpha_{\rm obs}$.
\end{proposition}
Equation~\eqref{eq:physical_certificate} is the distance between the intervals and vanishes when they overlap. One calibration event simultaneously covers both background endpoints. For prespecified targets that share the calibration, its failure probability is counted only once. The union bound in appendix~\ref{app:calibration_finite_data} applies even when the calibration and target coverage events are dependent.

\begin{table*}[t]
	\caption{Nominal readout parameters and error sources at $s=1$.
		The first two rows apply to both paths; the remaining rows apply only
		to the pointer. Channel definitions and ordering are given in
		appendix~\ref{app:circuit_sampling}.}
	\label{tab:noise_roles}
	\centering
	\small
	\renewcommand{\arraystretch}{1.2}
	\setlength{\tabcolsep}{8pt}
	\begin{tabular}{@{}p{\dimexpr0.25\textwidth-\tabcolsep\relax}
			p{\dimexpr0.40\textwidth-2\tabcolsep\relax}
			p{\dimexpr0.35\textwidth-\tabcolsep\relax}@{}}
		\toprule[0.8pt]
		\raggedright\textbf{Source} &
		\raggedright\textbf{Nominal setting} &
		\raggedright\textbf{Effect} \tabularnewline
		\midrule[0.45pt]
		\raggedright Analyzer tilt &
		\raggedright $Y$ tilted $10^\circ$ towards $X$ &
		\raggedright Real-state leakage \tabularnewline
		\raggedright Assignment and parity &
		\raggedright $(f_A,f_B,f_q)=(0.015,0.020,0.010)$ &
		\raggedright Correlation attenuation \tabularnewline
		\midrule[0.25pt]
		\raggedright Output phase &
		\raggedright $\delta_o=8^\circ$ &
		\raggedright Reduced fixed-$X$ response \tabularnewline
		\raggedright Pointer channels &
		\raggedright $p_{\rm dep}=0.040$, $\gamma=0.060$ &
		\raggedright Transverse attenuation \tabularnewline
		\raggedright Output assignment &
		\raggedright $(e_0,e_1)=(0.030,0.010)$ &
		\raggedright Offset and attenuation \tabularnewline
		\bottomrule[0.8pt]
	\end{tabular}
\end{table*}

The unknown detector response determines how many probes are needed. In dimension $d$, a real symmetric matrix describes the response to real inputs and has $d(d+1)/2$ independent entries. Each trusted preparation supplies one mean for a fixed detector setting. Identifying this matrix requires enough distinct probes.
\begin{theorem}
\label{thm:calibration_completeness}
For an input dimension $d\ge2$, exact means from trusted real probes identify the real-state response of an otherwise unrestricted fixed binary detector if and only if their real linear span contains every real symmetric input operator. Without ancillary inputs or a structural readout model, the minimum number of distinct probes is
\begin{equation*}
N_{\rm probe}^{\min}=\frac{d(d+1)}2.
\end{equation*}
For every incomplete family, a binary measurement followed by conditional pointer preparation defines a CPTP qubit-output readout that sends every tested probe to $I_2/2$ and another real input to a maximally coherent output. In the exact-mean model, the same spanning condition is necessary and sufficient for vanishing $X$ and $Y$ probe means to certify selectivity.
\end{theorem}

Let $W$ be a real symmetric operator orthogonal to the tested probes, normalized to $\|W\|_\infty=1$. The binary measurement with effects $(I_d\pm W)/2$ gives equally likely outcomes on every probe. For a real input eigenstate of $W$ with eigenvalue $q\in\{+1,-1\}$, the measurement returns $q$ with certainty. Preparing the output pointer in $|q_X\rangle$ then produces maximal leakage. Appendix~\ref{app:calibration_leakage} constructs this example and proves Theorem~\ref{thm:calibration_completeness}. As in detector tomography~\cite{Lundeen2009}, known inputs reveal the detector response; here only its real-state background is needed. Characterization with ancillary inputs~\cite{DAriano2004} uses a different calibration model.

The simulations use four computational-basis probes and six equal real superpositions of basis pairs. A pair superposition converts the detector's response to a real off-diagonal coherence into a binary mean. Subtracting the two corresponding basis contributions isolates that matrix element. Several pair states, including $(|00\rangle+|11\rangle)/\sqrt2$, require entangling preparation in a circuit implementation and place demands on relative phase and preparation fidelity. One binary setting gives ten probe means. Measuring both transverse quadratures gives twenty probe--setting combinations using the same ten states.

Complete calibration also admits a separable frame. The nine products from the local set $\{|0\rangle,|1\rangle,|+_X\rangle\}$ span $\operatorname{span}_{\mathbb R}\{I,X,Z\}^{\otimes2}$. The tenth probe is
\begin{equation*}
\begin{aligned}
\sigma_{YY}&=\tfrac14(I_4+Y\otimes Y)\\
&=\tfrac12\sum_{q=\pm1}
\bigl(|q_Y\rangle\langle q_Y|\bigr)^{\otimes2}.
\end{aligned}
\end{equation*}
The product $Y\otimes Y$ is real in the joint reference, even though neither local $Y$ eigenstate is real in its own reference. Preparing both qubits in the same randomly chosen $Y$ eigenstate cancels the local $Y$ averages and retains their correlation. This supplies the tenth direction, which mixtures of products of locally real states cannot probe. The separable set replaces entangling gates by phase-referenced local $Y$ preparation and a shared random bit. The error radii and shot allocations below refer to the pure probe set. A change of probe set changes the inverse map used to propagate count uncertainties.

If independent characterization supports $A_+=bI_4+cX\otimes Z$, then $|\pm_X\rangle|0\rangle$ attain the two extreme means $b\pm c$. The smaller lower limit and the larger upper limit of the two probe intervals bound the full real-state range under this assumption, regardless of the signs or sizes of $b$ and $c$. With a fixed calibration budget, concentrating counts on these two settings reduces their sampling uncertainty. Complete calibration is preferable when an additional real response, such as a cross-talk term, could be comparable with the gap to be certified. Its calibration cost can be shared across targets while the detector remains stable. The comparisons below count input copies. Preparation and measurement time also depend on which probe states and settings the hardware requires.

For the complete calibration, we use the $m=d(d+1)/2$ pure probes
\begin{align}
&\sigma_i=|i\rangle\langle i|, \sigma_{ij}=|s_{ij}\rangle\langle s_{ij}|,\nonumber\\
&|s_{ij}\rangle=(|i\rangle+|j\rangle)/\sqrt2,
\label{eq:pure_probe_frame}
\end{align}
\begin{figure*}[t]
\centering
\includegraphics[width=0.97\textwidth]{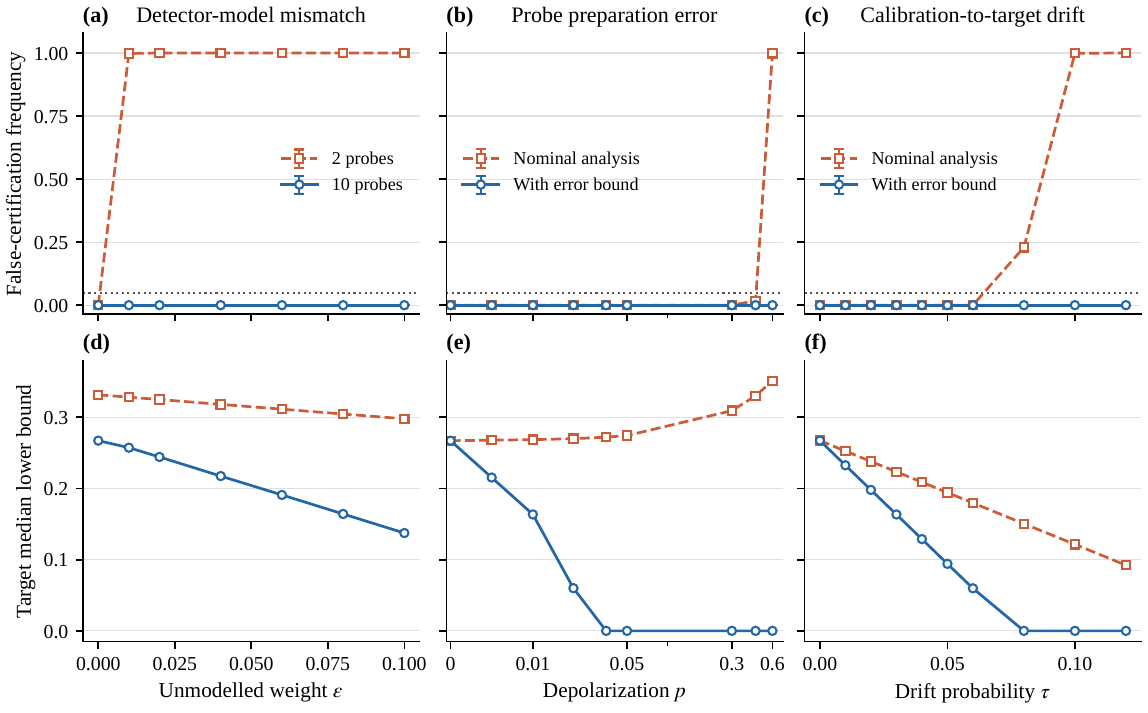}
\caption{\textcolor{black}{Tests of model mismatch, imperfect preparation and drift at the nominal pointer setting. The top row shows the false-certification frequency over repeated measurements of $\rho_{\rm ctrl}$, with pointwise exact $95\%$ Monte Carlo intervals. The bottom row shows the median bound for $\rho_{\rm tar}$. (a,d) A stationary $Y\otimes Y$ contribution of weight $\varepsilon$ is unmodelled by the two-probe procedure. (b,e) The calibration probes alone undergo depolarization of strength $p$, shown on a scale linear near zero and logarithmic at larger values. (c,f) Between the two blocks the detector acquires a negative-outcome branch of probability $\tau$. The nominal analyses in (b,c,e,f) use complete calibration and the baseline assumptions. The error-aware analyses expand the relevant confidence intervals by the bounds in appendix~\ref{app:stress}. The dotted line marks $0.05$. Each point uses 5000 repetitions, with a budget of $2.2\times10^6$ input copies per repetition.}}
\label{fig:calibration_stress}
\end{figure*}

Here $0\le i<d$ for basis probes and $0\le i<j<d$ for pair probes. From mean intervals with centers $c_i,c_{ij}$ and half-widths $r_i,r_{ij}$, form the real symmetric matrices
\begin{align}
&\widehat A_{ii}=c_i,
\widehat A_{ij}=c_{ij}-(c_i+c_j)/2,\nonumber\\
&E_{ii}=r_i, E_{ij}=r_{ij}+(r_i+r_j)/2.
\label{eq:interval_matrices}
\end{align}
For each individual probe interval, its midpoint minimizes the largest absolute deviation allowed by that interval. Each basis-probe midpoint contributes to $d-1$ off-diagonal estimates. Equation~\eqref{eq:interval_matrices} accounts for this reuse by including $r_i/2$ in each error entry affected by probe $i$. The off-diagonal entries for $i<j$ are extended by symmetry.

\begin{proposition}
\label{prop:matrix_calibration}
Fix the readout and trusted probes before sampling. If all probe intervals cover with joint failure probability at most $\alpha_{\rm cal}$, set $r_E=\lambda_{\max}(E)$. The interval
\begin{equation*}
\begin{aligned}
m^{\rm L}&=\max\{-1,\lambda_{\min}(\widehat A)-r_E\},\\
M^{\rm U}&=\min\{1,\lambda_{\max}(\widehat A)+r_E\}
\end{aligned}
\end{equation*}
contains the real-state response interval on that event. Together with a target interval of failure probability at most $\alpha_{\rm obs}$, it gives equation~\eqref{eq:physical_certificate} at confidence level $1-\alpha_{\rm cal}-\alpha_{\rm obs}$, conditional on the fixed setup.

\end{proposition}
Appendix~\ref{app:interval_allocation} gives the spectral bound and the allocation rule. For two qubits and equal probe half-widths $r$, an error row has one diagonal entry bounded by $r$ and three off-diagonal entries bounded by $2r$. Its row sum is $7r$. Adding the norms of the ten dual operators separately gives $12r$ for the same intervals. This comparison holds the shots and the observed counts fixed. The smaller matrix radius comes from bounding the operator assembled from all the entrywise errors.

Each shot at a fixed setting is a $\pm1$ observation. Independent shots with a common success probability give a binomial count, so we invert its two tails with Clopper--Pearson intervals~\cite{ClopperPearson1934}. The construction is valid at finite $n$, including counts near zero or $n$, without a normal approximation~\cite{ChristandlRenner2012,Wang2019Confidence}. For the reported $95\%$ bound we assign $0.025$ to calibration and $0.025$ to the target before sampling. The calibration budget is split equally over the probes; a union bound controls their joint coverage. This error split is a design choice held fixed across the comparisons. Shot allocation is a separate decision, made using a mean-independent Hoeffding radius. If the readout direction is selected from the target data, a separate pretest or simultaneous intervals over the candidates are required (appendix~\ref{app:models_coverage}).

\subsection{Performance under nominal noise}
The two paths in Fig.~\ref{fig:certification-overview}(b) share the local analyzers and the parity circuit. Tilting the input analyzer adds a real $X\otimes Z$ response. The output rotation $R_z(\delta_o)$ rotates the prepared pointer and reduces the transverse signal measured along $X$.

Table~\ref{tab:noise_roles} specifies the nominal circuit parameters. The noise scale $s$ multiplies the listed angles and probabilities, with $s=0$ for the ideal circuit, $s=1$ for the nominal setting, and $s=2$ for doubled errors. Varying $s$ tracks their combined effect. Appendix~\ref{app:circuit_sampling} gives the gain and offset for each path.

For both paths, the effective observable is
\begin{equation}
A=bI_4+g\bigl(\cos\delta\,Y\otimes Z+\sin\delta\,X\otimes Z\bigr).
\label{eq:noisy_observable}
\end{equation}
For an input state $\rho$, the mean recorded outcome is $\Tr(A\rho)$. Here $g$ is the gain, $b$ is the offset, and $\delta$ is the input tilt. We write $a=g\cos\delta$ and $c=g\sin\delta$ for the coefficients of the odd signal $Y\otimes Z$ and the even leakage $X\otimes Z$, respectively. The real-state range is $[b-|c|,b+|c|]$. We use the exact endpoints to assess coverage in the simulation and infer the reported calibration limits only from probe counts.

We test a target with nonzero signal and two controls:
\begin{align}
\rho_{\rm tar}&=\tfrac14(I_4+0.6Y\otimes Z),\nonumber\\
\rho_{\rm real}&=\tfrac14(I_4-X\otimes Z),\nonumber\\
\rho_{\rm blind}&=|0\rangle\langle0|\otimes|+_Y\rangle\langle+_Y|.
\label{eq:noisy_controls}
\end{align}
Their imaginarity robustnesses are $0.6$, zero, and one, respectively. The target has $Y\otimes Z$ expectation $0.6$ and vanishing $X\otimes Z$ expectation, so its mean is $b+0.6a$. The real control has $X\otimes Z$ expectation $-1$ and reaches the lower background endpoint for $c\ge0$. For $\rho_{\rm blind}$, Bob is in $|+_Y\rangle=(|0\rangle+i|1\rangle)/\sqrt2$. This state's $Z$ expectation vanishes, so both correlations in Eq.~\eqref{eq:noisy_observable} vanish and the mean equals $b$. A zero certificate here reflects the choice of measurement: no number of shots along this readout direction can recover the undetected component.

We compare four shot allocations. The first three assign half the copies to calibration and use two probes, ten equally sampled probes, or ten probes with more copies assigned to basis probes. The basis-weighted design accounts for the use of each basis mean in its own diagonal estimate and several pair estimates. The fourth design uses ten probes and allocates copies jointly across basis probes, pair probes and the target. With the reported error budgets, minimizing the mean-independent Hoeffding radius in appendix~\ref{app:interval_allocation} assigns about $89.96\%$ of copies to calibration and $10.04\%$ to the target before integer rounding. The real background is reconstructed from ten settings and the target uses one. The larger calibration share comes from how uncertainties in those settings accumulate in the matrix radius. The final certificate uses the binomial intervals from the realized counts.

For the nominal study, we drew binomial counts from the propagated circuit probabilities for 504 conditions, using 5000 independent repetitions per condition, and applied Eq.~\eqref{eq:physical_certificate}. A separate Qiskit Aer~\cite{Qiskit2024} circuit simulation checks the propagation model (appendix~\ref{app:circuit_sampling}).

For pointer readout at $s=1$, the real control has mean $b-c\simeq-0.1602$. At $N=22{,}000$, the uncalibrated test rejects zero response in all 5000 repetitions, yielding 5000 false certifications of imaginarity for the real control. With complete calibration the relevant comparison is to the lower real-state endpoint. It gives $0/5000$ false certifications at each of the seven budgets in Fig.~\ref{fig:calibration_controls}(a); the matched two-probe method gives $2/5000$ at $N=22{,}000$. For a point with zero observed events, the upper endpoint of the two-sided $95\%$ Monte Carlo interval is about $7.4\times10^{-4}$. Across the nominal real controls and designs, the largest observed frequency is $0.001$. The observed lower-bound coverage is at least $0.999$ in each of the 504 nominal conditions. These empirical frequencies describe the simulated conditions; the analytical confidence guarantee is at least $95\%$ for each fixed condition.

Figure~\ref{fig:calibration_controls}(b) separates two sources of improvement. The matched two-probe model has narrower limits because it estimates only the two extremes it assumes for the real-state response. At $s=1$ and $N=220{,}000$, the ten-probe pointer median rises from zero with the triangle radius to $0.1158$ with the matrix radius on the same counts. Keeping the matrix radius and changing the shot allocation raises it to $0.1660$. The first comparison isolates the effect of error propagation, and the second shows the effect of shot allocation. At the same noise scale and budget, direct parity with the joint allocation gives a median lower bound of $0.2106$ (data not shown).

In the infinite-sample limit the target lies on the upper side of the midpoint $b$. Along the simulated trajectory, $c\ge0$, so subtracting the upper endpoint gives
\begin{equation*}
L_\infty=[(b+0.6a)-(b+c)]_+
       =g[0.6\cos\delta-\sin\delta]_+ .
\end{equation*}
Thus the offset cancels, and increasing the input tilt both reduces the desired projection and raises the real-state background relative to $b$. At $s=1$, the pointer's gain is about $88.5\%$ of the direct gain, because its phase rotation, transverse attenuation and final assignment multiply the parity gain by the factors in appendix~\ref{app:circuit_sampling}. This accounts for the ratio of the exact limits, $0.3369$ for the pointer and $0.3808$ for direct parity. In the pointer example, $b=-0.02$. A symmetric background enclosure uses the magnitude of the lower endpoint even for this positive target, reducing the bound by $2|b|=0.04$ to $0.2969$. Direct parity has $b=0$, so its exact bound is the same with either background enclosure [Fig.~\ref{fig:calibration_controls}(c,d)].

\subsection{Calibration stress tests}
\label{sec:stress}
We vary one assumption at a time at the nominal pointer setting, with 5000 independent repetitions per condition. Each repetition uses $N=2.2\times10^6$ input copies, split equally between calibration and target measurements. Alongside $\rho_{\rm tar}$, we test the real control $\rho_{\rm ctrl}=(I_4-X\otimes Z)(I_4-Y\otimes Y)/4$, the joint $-1$ eigenstate projector of the two commuting correlations. Appendix~\ref{app:stress} specifies the three scans.

\emph{Detector mismatch.} In both the calibration and target measurement blocks, the detector observable includes a $Y\otimes Y$ term of weight $\varepsilon$ that is invisible to the two-probe model. At $\varepsilon=0.01$ the two-probe design falsely certifies $4990/5000$ trials. Complete calibration reports $0/5000$ at every tested weight. The extra term widens the real-state range and dilutes the target signal. The ten-probe target median falls to $0.1374$ at $\varepsilon=0.10$ [Fig.~\ref{fig:calibration_stress}(a,d)].

\emph{Probe preparation.} Depolarization of strength $p$ acts only on the calibration probes, so the analysis assuming ideal probes infers a real-state range that is too narrow. At $p=0.60$, that analysis gives $4993/5000$ false certifications. Widening the probe intervals by the trace-norm tolerance gives $0/5000$ over the scan. The corrected target median falls to $0.0599$ at $p=0.02$ and is zero at $p=0.05$ [Fig.~\ref{fig:calibration_stress}(b,e)].

\emph{Drift.} The target block forces outcome $-1$ with probability $\tau$, pushing the real control below the calibrated lower endpoint. At $\tau=0.10$, using the original endpoints gives $4994/5000$ false certifications. Expanding them by the bound $2\tau$ gives $0/5000$. At $\tau=0.03$, applying the margin to the same counts lowers the target median from $0.2235$ to $0.1635$ [Fig.~\ref{fig:calibration_stress}(c,f)].

\section{Discussion}
\label{sec:discussion}
The qubit examples distinguish an error in the calibrated background from a lack of sensitivity in the measured observable. Complete calibration can identify the additional stationary $Y\otimes Y$ response because the probes span the real symmetric space. By contrast, the blind state in Eq.~\eqref{eq:noisy_controls} has no expectation along the $Y\otimes Z$ direction. Reducing the uncertainty on the background cannot give that state a signal in this setting. The pure-state construction in Theorem~\ref{thm:fixed_readout_blind} extends the same limitation to any fixed selective qubit-output readout in $d\ge3$.

Choosing the reduced design requires assessing whether an unmodelled response could close the gap to be certified (Sec.~\ref{sec:real_state_calibration}). The finite-sample performance of the separable frame depends on its own reconstruction and preparation errors. In the nominal noise model, the extra pointer stages reduce the certification bound relative to direct parity.

Drift between calibration and target acquisition can shift the relevant background endpoints. Interleaving probe and target shots, repeating reference probes during acquisition, and analysing shorter time blocks can diagnose temporal variations and help plan recalibration. Reference probes constrain the directions they sample. A transferable bound on the whole real-state response requires control of the drift over the remaining directions as well. An independent operator-norm bound provides such a margin. The binomial intervals additionally require independent shots of constant success probability within each setting. Correlations or changes within a setting call for confidence intervals for that sampling process.

A preparation tolerance and a drift tolerance enter the analysis at different stages. Preparation errors change the response assigned to each nominal probe before reconstruction. Inter-block drift changes the observable that the reconstructed endpoints must cover. The examples illustrate why these margins persist as counting noise decreases. Tighter bounds in a hardware implementation would require measurements of preparation and detector stability in the same phase reference as the certification task.

\funding{This work was supported by the National Natural Science Foundation of China under Grant 12175147; the Jiangxi Provincial Natural Science Foundation under Grant 20252BAC200156; the Zhejiang Provincial Natural Science Foundation under Grant LZ24A050005; the Early-Career Young Scientists and Technologists Project of Jiangxi Province under Grant 20244BCE52197; the Doctoral Research Startup Fund Project of East China University of Technology under Grant DHBK2024029; and the specific research fund of the Innovation Platform for Academicians of Hainan Province under Grant YSPTZX202215.}

\data{The data that support the findings of this article are openly available~\cite{GuoQST106508Data}.}

\FloatBarrier
\appendix
\numberwithin{equation}{section}
\section{Readout structure}
\label{app:algebraic_readout}

Let $\D_d$ be the density operators on $\mathbb C^d$. For the involution $\Theta$ and conjugation map $T_\Theta$ of Sec.~\ref{sec:certification_identity}, write
\begin{equation*}
\begin{aligned}
\F_\Theta&=\{\sigma\in\D_d:T_\Theta(\sigma)=\sigma\},\\
\mathsf H_\Theta^\pm&=\{A=A^\dagger:T_\Theta(A)=\pm A\}.
\end{aligned}
\end{equation*}
The input reference for real states and the output incoherent basis are fixed independently. Standard conjugation is denoted by $K$, with $K_{AB}=K_A\otimes K_B$ for two qubits; Pauli operators refer to the declared local bases. We use the operator norm $\|\cdot\|_\infty$, trace norm $\|M\|_1=\Tr\sqrt{M^\dagger M}$, spectral absolute value $|H|=\sqrt{H^2}$ for Hermitian $H$, and $[x]_+=\max\{x,0\}$.

\begin{lemma}
\label{lem:real_structure}
For an antiunitary involution $\Theta$:
\begin{enumerate}
\item[(i)] $T_\Theta$ is a conjugate-linear, multiplicative, adjoint-preserving involution that preserves positivity and Schatten norms.
\item[(ii)] A $\Theta$-real orthonormal basis exists. Hermitian operators decompose into trace-orthogonal parts $A_\pm=[A\pm T_\Theta(A)]/2$.
\item[(iii)] The real states span $\mathsf H_\Theta^+$ over $\mathbb R$. For Hermitian $B$,
\begin{align*}
T_\Theta(B)=-B\quad\Longleftrightarrow\quad \Tr(B\sigma)=0
\end{align*}
where the condition on the right holds for every $\sigma\in\F_\Theta$.
\item[(iv)] Real-valued spectral calculus commutes with $T_\Theta$. In particular, $|H|$ is even and $\sgn(H)$ is odd whenever $H$ is odd, with $\sgn(0)=0$.
\item[(v)] In a $\Theta$-real basis, the two sectors are real symmetric and purely imaginary skew-symmetric matrices, with dimensions
\begin{align*}
\dim_{\mathbb R}\mathsf H_\Theta^+=d(d+1)/2,~~
\dim_{\mathbb R}\mathsf H_\Theta^-=d(d-1)/2.
\end{align*}
\end{enumerate}
\end{lemma}
\begin{proof}
Every vector decomposes uniquely as $v=a+ib$, where $a=(v+\Theta v)/2$ and $b=(v-\Theta v)/(2i)$ are $\Theta$-fixed. Their real vector space has dimension $d$ and real inner products, so Gram--Schmidt gives the required basis. Entrywise conjugation then gives (i), (ii) and (v).

The real states $I_d/d$ and $I_d/d\pm\nu F$, for traceless even $F$ and sufficiently small positive $\nu$, span $\mathsf H_\Theta^+$. Trace orthogonality gives (iii). Applying $T_\Theta$ to the spectral projections proves (iv), since the eigenvalues are real. The real-basis construction fails for $\Theta^2=-I$.
\end{proof}

Let $\I_{d'}$ denote the states diagonal in the declared output basis. Selectivity means $\Lambda(\F_\Theta)\subseteq\I_{d'}$, with $\A_\Theta$ denoting the qubit-output class (cf.~\cite{Xie2026Breaking}). Coherence robustness minimizes $s\ge0$ in the mixing condition~\cite{Napoli2016,Piani2016}
\begin{equation*}
C_R^{(d')}(\tau)
=\min\limits_{\omega\in\D_{d'}}\left\{s:\frac{\tau+s\omega}{1+s}\in\I_{d'}\right\}.
\end{equation*}
For a qubit, $\tau=(I_2+aX+bY+cZ)/2$, this reduces to its $\ell_1$ coherence~\cite{Baumgratz2014}:
\begin{align*}
C_R^{(2)}(\tau)&=C_{\ell_1}(\tau)=2|\tau_{01}|=\sqrt{a^2+b^2}.
\end{align*}
These output means give the characterization in Theorem~\ref{thm:heisenberg_characterization}.
\begin{proof}
Selectivity requires both transverse means to vanish on every real state, so Lemma~\ref{lem:real_structure}(iii) gives the oddness criterion. Maximizing over the output phase gives equation~\eqref{eq:transverse_support}; positivity and identity preservation by $\Lambda^\dagger$ ensure $B_\varphi$ has operator norm at most one.

Define the linear map $\Phi$ by $\Phi(I_2)=I_d$ and $\Phi(Q)=B_Q$ for $Q=X,Y,Z$. Its Choi matrix $\sum_{i,j=0}^1|i\rangle\langle j|\otimes\Phi(|i\rangle\langle j|)$ is half the block matrix in the theorem, so positivity of that block is equivalent to complete positivity~\cite{Choi1975}. Since $\Phi$ is completely positive, so is its adjoint $\Lambda=\Phi^\dagger$. Unitality of $\Phi$ makes $\Lambda$ trace-preserving, and oddness of $B_X$ and $B_Y$ makes it selective. Starting from a selective channel gives the same block condition.
\end{proof}
Equivalently, the compatibility condition is $w(B_X+iB_Y)\le1$, where $w(M)=\max\limits_{u\in\mathbb C^d}\{|\langle u|M|u\rangle|:\|u\|=1\}$ is the numerical radius~\cite{LewisOverton2019}.

\section{Capacity and blind states}
\label{app:capacity_consequences}

The input robustness is defined over $s\ge0$~\cite{Hickey2018,Wu2021PRA,Vidal1999,Steiner2003}:
\begin{equation*}
\R_\Theta(\rho)=\min\limits_{\tau\in\D_d}\left\{s:\frac{\rho+s\tau}{1+s}\in\F_\Theta\right\}.
\end{equation*}
Write the odd part of $\rho$ and the witness given by its spectral sign as
\begin{align*}
H_{\Theta,\rho}=\tfrac12[\rho-T_\Theta(\rho)],~~G_{\Theta,\rho}=\sgn(H_{\Theta,\rho}),
\end{align*}
and let
\begin{align*}
\mathcal W_\Theta=\{G=G^\dagger:\ &T_\Theta(G)=-G, \|G\|_\infty\le1\}.
\end{align*}
In a $\Theta$-real basis, the known state identities~\cite{Wu2021PRA,LiHua2023,ZhangLi2025,LiangWitness2026} take the form
\begin{equation}
\begin{aligned}
\R_\Theta(\rho)&=\|H_{\Theta,\rho}\|_1\\
&=\max\limits_{G\in\mathcal W_\Theta}\{|\Tr(G\rho)|\}\\
&=2P_{\rm succ}^{\rm opt}\bigl(\rho,T_\Theta(\rho)\bigr)-1.
\end{aligned}
\label{eq:known_state_identity}
\end{equation}
Here $P_{\rm succ}^{\rm opt}$ is the maximum success probability for distinguishing the two equally likely states~\cite{Helstrom1976,Holevo1982}.

Set $H=H_{\Theta,\rho}$, $r=\|H\|_1$ and $\rho_+=\rho-H\in\F_\Theta$. For $r>0$, the operator $\tau=(|H|-H)/r$ is a state, and $\rho+r\tau=\rho_++|H|$ is even. This gives $\R_\Theta(\rho)\le r$. On the other hand, $G=\sgn(H)$ is odd and satisfies $\Tr(G\rho)=r$. For any state $\omega$ and $s\ge0$ such that $(\rho+s\omega)/(1+s)\in\F_\Theta$, oddness of $G$ gives $r=-s\Tr(G\omega)\le s$, since $\|G\|_\infty\le1$. If $r=0$, the state is real and both expressions vanish. For every $F\in\mathcal W_\Theta$, trace orthogonality and duality give $|\Tr(F\rho)|=|\Tr(FH)|\le r$, with equality at $G$. The Helstrom formula gives the final equality.

These identities give the capacity in Theorem~\ref{thm:main_certification}.
\begin{proof}
The POVM $\{E_\pm^G\}$ and conditional states $|\pm_X\rangle$ define the CPTP map~\eqref{eq:pointer_channel}~\cite{Horodecki2003}. By oddness of $G$, the pointer sends real inputs to $I_2/2$, and its output coherence is $|\Tr(G\rho)|$. Equation~\eqref{eq:known_state_identity} gives equality at $G=G_{\Theta,\rho}$, while Theorem~\ref{thm:heisenberg_characterization} bounds all selective readouts by placing $B_\varphi$ in $\mathcal W_\Theta$.

In any finite output dimension, selectivity sends an admissible mixture to $[\Lambda(\rho)+s\Lambda(\tau)]/(1+s)\in\I_{d'}$. Minimizing over such mixtures gives the output coherence bound.
\end{proof}
For the pointer, $B_Y=B_Z=0$, so the Choi condition is $I_d\pm G\ge0$.

For a fixed readout, the unmeasured imaginary directions yield the blind states in Theorem~\ref{thm:fixed_readout_blind}.
\begin{proof}
For $d=2$, the odd sector is generated by $J_\Theta$, represented by $Y$ in a real basis. Since $J_\Theta^2=I_2$, writing $H_{\Theta,\rho}=hJ_\Theta$ gives $|\Tr(J_\Theta\rho)|=2|h|=\R_\Theta(\rho)$. The pointer with $G=J_\Theta$ therefore attains $\R_\Theta(\rho)$ for every qubit input.

For $d\ge3$, fix three $\Theta$-real orthonormal vectors and write $B_Q=\Lambda^\dagger(Q)$. Odd Hermitian operators on their span form a three-dimensional real space, so the two conditions $\Tr(B_XH)=\Tr(B_YH)=0$ admit nonzero $H$. Being purely imaginary and skew-symmetric on this support, $H$ has eigenvalues $\{\lambda,0,-\lambda\}$ with $\lambda>0$. Extend it by zero and set $\rho_*=(|H|+H)/(2\lambda)$, the projector onto its positive eigenvector. Lemma~\ref{lem:real_structure} gives $T_\Theta(\rho_*)=(|H|-H)/(2\lambda)$, the orthogonal negative-eigenvector projector. Hence $\R_\Theta(\rho_*)=1$. For $Q=X,Y$, trace orthogonality and the choice of $H$ give
\begin{align*}
\Tr(B_Q\rho_*)=[\Tr(B_Q|H|)+\Tr(B_QH)]/(2\lambda)=0.
\end{align*}

For $0<t<1$, the mixture $\rho_t$ has smallest eigenvalue $(1-t)/d$ and odd part $tH/(2\lambda)$. It is full rank with robustness $t$ and zero transverse response, since both components have zero response. These blind states approach $I_d/d$ as $t\to0$, and for every fixed selective readout in dimension at least three give
\begin{equation*}
\inf\limits_{\rho\in\D_d}\left\{
\frac{C_R^{(2)}[\Lambda(\rho)]}{\R_\Theta(\rho)}:\R_\Theta(\rho)>0\right\}=0\qedhere
\end{equation*}
\end{proof}
The pure blind state strengthens the dimension argument for finite odd-witness families~\cite{LiangWitness2026}.

The simulated family $\rho_{AB}(r)=(I_4+rY\otimes Z)/4$ is positive semidefinite for $|r|\le1$. Its spectrum consists of two copies of $(1+r)/4$ and two copies of $(1-r)/4$. Its odd part is $rY\otimes Z/4$, and equation~\eqref{eq:known_state_identity} gives robustness $|r|$, attained by the correlation witness $Y\otimes Z$.

\section{Readout bounds}
\label{app:restricted_imperfect}

For the subspace $\mathsf S$ in Proposition~\ref{prop:restricted_subspace_capacity}, each contraction in $\mathsf S\cap\mathcal W_\Theta$ has an implementable pointer~\eqref{eq:pointer_channel} and satisfies $|\Tr(G\rho)|\le\R_\Theta(\rho)$ by Eq.~\eqref{eq:known_state_identity}.
\begin{proof}
Theorem~\ref{thm:heisenberg_characterization} expresses the coherence of any allowed channel as $\max\limits_{\varphi\in[0,2\pi)}\{\Tr(B_\varphi\rho)\}$, with $B_\varphi\in\mathsf S\cap\mathcal W_\Theta$. Each feasible $G$ also has a realizable pointer with transverse observables $(G,0)$ and coherence $|\Tr(G\rho)|$, so the channel and witness optima coincide. The allowed witness set is compact and symmetric under sign reversal, so the maximum exists and the absolute value can be omitted. In a basis $\{O_k\}$ of $\mathsf S$, writing $G=\sum_kc_kO_k$ gives the semidefinite program
\begin{equation*}
\max\limits_{\bm c\in\mathbb R^q}\left\{
\sum_kc_k\Tr(O_k\rho):-I_d\le\sum_kc_kO_k\le I_d\right\}.\qedhere
\end{equation*}
\end{proof}

For a nonempty finite menu $\mathcal G\subseteq\mathcal W_\Theta$, selecting one pointer gives $\Gamma^{\mathcal G}_{\Theta\to C}(\rho)=\max\limits_{G\in\mathcal G}\{|\Tr(G\rho)|\}$, and random mixing cannot increase this value. Recording trial settings permits linear combinations, which require a contraction to define a witness and synthesis to implement its pointer. If $\mathcal G\subseteq\mathsf S$, its capacity is bounded by the subspace capacity and by $\R_\Theta(\rho)$, and attains the latter exactly when it contains an optimizing witness.

With shared data for selection and certification, simultaneous intervals $|\widehat g_G-\Tr(G\rho)|\le\Delta_G$ give the lower bound $\max\limits_{G\in\mathcal G}\{[|\widehat g_G|-\Delta_G]_+\}$ on the menu capacity. Separate setup data allow conditional coverage for the selected witness. A target-independent witness can miss the optimum.

The comparison in Fig.~\ref{fig:restriction-ensemble} uses standard conjugation $K_{AB}=K_A\otimes K_B$ and the three observables
\begin{equation*}
O_1=I\otimes Y,~~
O_2=Y\otimes X,~~
O_3=Y\otimes Z.
\end{equation*}
They pairwise anticommute, so $\|\sum_kc_kO_k\|_\infty=\|\bm c\|_2$. With $\mathsf S_3=\operatorname{span}_{\mathbb R}\{O_1,O_2,O_3\}$, $\mathcal G_3=\{O_1,O_2,O_3\}$ and $g_k=\Tr(O_k\rho)$, the two capacities are
\begin{equation*}
\begin{aligned}
\Gamma^{R,\mathsf S_3}_{K_{AB}\to C}(\rho)&=\sqrt{g_1^2+g_2^2+g_3^2},\\
\Gamma^{\mathcal G_3}_{K_{AB}\to C}(\rho)&=\max\limits_{k\in\{1,2,3\}}\{|g_k|\}.
\end{aligned}
\end{equation*}
The $220$ Hilbert--Schmidt states were generated as $\rho=QQ^\dagger/\Tr(QQ^\dagger)$, with independent standard-normal real and imaginary entries in each $4\times4$ matrix $Q$. The minimum, mean, median and maximum capture ratios are $0.114$, $0.842$, $0.982$ and $1.000$ for the subspace, and $0.108$, $0.708$, $0.752$ and $0.996$ for the menu. The menu value is strictly smaller for all $220$ states. This comparison uses exact expectations, without uncertainty from witness selection.

For Proposition~\ref{prop:leakage_bound}, write $B_Q=\Lambda^\dagger(Q)$ and use the leakage $\epsilon_\Lambda$ defined in Sec.~\ref{sec:real_state_calibration}.
\begin{proof}
Decompose $\rho=\rho_++H$, with $\rho_+=[\rho+T_\Theta(\rho)]/2\in\F_\Theta$ and $H=[\rho-T_\Theta(\rho)]/2$. The transverse output vector is $\bm u+\bm v$, where $u_Q=\Tr(B_Q\rho_+)$ and $v_Q=\Tr(B_QH)$ for $Q=X,Y$. By the definition of leakage, $\|\bm u\|_2\le\epsilon_\Lambda$. Positivity and unitality of $\Lambda^\dagger$ ensure that $B_\varphi=\Lambda^\dagger(X_\varphi)$ is a Hermitian contraction, so trace duality gives
\begin{equation*}
\|\bm v\|_2=\max\limits_{\varphi\in[0,2\pi)}\{\Tr(B_\varphi H)\}\le\|H\|_1=\R_\Theta(\rho).
\end{equation*}
The Euclidean triangle inequality then proves equation~\eqref{eq:leakage_bound}. For a single quadrature, the same decomposition gives $|\Tr(A_\varphi\rho_+)|\le\epsilon_{\Lambda,\varphi}$ and $|\Tr(A_\varphi H)|\le\|H\|_1$; their sum yields equation~\eqref{eq:quadrature_leakage_bound}.
\end{proof}
The single-quadrature argument also applies when binary outcomes are misassigned, provided the phase is fixed before final sampling or the inference accounts for its selection. The even part of $A_\varphi$ has real extremal eigenvectors in a $\Theta$-real basis, giving $\epsilon_{\Lambda,\varphi}=\|[A_\varphi+T_\Theta(A_\varphi)]/2\|_\infty$, consistent with real-part witness thresholds~\cite{LiangWitness2026,XieSpectral2026}. Reconstructing the full transverse response requires both quadratures, since a phase rotation may introduce an unmeasured component. The measured response and subtracted leakage must refer to the same measurement.

\section{Calibration}
\label{app:calibration_finite_data}
\label{app:calibration_leakage}
\label{app:models_coverage}

Trusted real probes and targets use the same stationary readout. This restricted tomography of an unrestricted detector~\cite{Lundeen2009} uses unassisted probes (cf.~ancilla-assisted calibration~\cite{DAriano2004}).

Using the even--odd decomposition of appendix~\ref{app:algebraic_readout}, we prove Theorem~\ref{thm:calibration_completeness} for a finite probe family $\mathcal P=\{\sigma_j\}$. The required spanning condition is
\begin{equation*}
\operatorname{span}_{\mathbb R}\mathcal P=\mathsf H_\Theta^+.
\end{equation*}
\begin{proof}
The response to real states depends only on the even part $A_+=[A+T_\Theta(A)]/2$. When the probes span $\mathsf H_\Theta^+$, the map $A_+\mapsto\{\Tr(A_+\sigma):\sigma\in\mathcal P\}$ is one-to-one, so the means determine $A_+$. The same spanning condition certifies selectivity when all probe means vanish: if $B_Q=\Lambda^\dagger(Q)$ satisfies $\Tr(B_Q\sigma_j)=0$ for every probe and $Q=X,Y$, trace orthogonality makes both $B_Q$ odd. Their expectations then vanish on every real state.

To show how incomplete calibration fails for a physical detector, suppose that $\mathsf S=\operatorname{span}_{\mathbb R}\mathcal P$ is a proper subspace of $\mathsf H_\Theta^+$. Choose a nonzero $W\in\mathsf H_\Theta^+\cap\mathsf S^\perp$ and normalize it so that $\|W\|_\infty=1$. The effects $(I_d\pm W)/2$, followed by preparation of $|\pm_X\rangle$, define the CPTP map
\begin{equation*}
\Lambda_W(A)=\tfrac12[\Tr(A)I_2+\Tr(WA)X].
\end{equation*}
Every tested probe is mapped to $I_2/2$. However, $W$ is real symmetric in a $\Theta$-real basis and has a real unit eigenvector with eigenvalue $+1$ or $-1$. The projector onto that vector is a real input mapped to $|+_X\rangle$ or $|-_X\rangle$, respectively. The real-state leakage is therefore maximal despite zero response on all tested probes:
\begin{equation*}
\Lambda_W(\sigma_j)=I_2/2, ~~
\epsilon_{\Lambda_W}=1.
\end{equation*} A readout that outputs $I_2/2$ on every input gives the same probe means. The incomplete family cannot distinguish a selective readout from one with maximal leakage.

Since $\dim_{\mathbb R}\mathsf H_\Theta^+=d(d+1)/2$, at least this many probes are needed to span the space. The bound is attained by the $d$ basis projectors and the $d(d-1)/2$ projectors onto $(|i\rangle+|j\rangle)/\sqrt2$. Subtracting half of each corresponding basis projector from a pair projector isolates its symmetric off-diagonal component. These probes therefore span $\mathsf H_\Theta^+$.
\end{proof}

This count concerns different preparations, not measurement trials. Measuring both quadratures requires $d(d+1)$ probe--quadrature settings; a single quadrature uses half as many but does not establish full selectivity. Finite data bound responses without proving that they vanish exactly.

We condition on a setup record $\mathcal D_{\rm pre}$ fixing the readout, reference frames, calibration model, settings, shot counts and failure budgets before final sampling. Each setting has independent outcomes with a constant mean, and shared calibration must cover every prespecified target. Separate setup data may select a witness or its sign.

Proposition~\ref{prop:finite_data_validity} converts coverage guarantees into an imaginarity bound.
\begin{proof}
Write $\rho=\rho_++H$, where $\rho_+=(\rho+T_\Theta(\rho))/2\in\F_\Theta$ and $\|H\|_1=\R_\Theta(\rho)$. Trace duality gives $|\Tr(AH)|\le\R_\Theta(\rho)$ since $\|A\|_\infty\le1$, and $\Tr(A\rho_+)\in[m_A,M_A]$. On joint coverage the two intervals contain $\mu(\rho)$ and $\Tr(A\rho_+)$, respectively. Their distance is at most $|\Tr(AH)|$, proving Eq.~\eqref{eq:physical_certificate}. The union bound covers the shared background event and all prespecified target intervals. Averaging over $\mathcal D_{\rm pre}$ preserves coverage.
\end{proof}

For uncertain probe preparation, let $\widetilde\sigma_j$ be the actual density matrix and let the intended real probe be $\sigma_j$. Suppose independent characterization bounds $\|\widetilde\sigma_j-\sigma_j\|_1\le\eta_j$. The observed probe means refer to $\widetilde\sigma_j$, and trace duality bounds the shift from the nominal means by $\eta_j$ because $\|A\|_\infty\le1$. Thus a measured interval $[\ell_j,u_j]$ for the actual probe gives a nominal-probe interval
\begin{equation*}
[\max\{-1,\ell_j-\eta_j\},\min\{1,u_j+\eta_j\}].
\end{equation*}
Use these intervals in the reconstruction. If the tolerances are themselves statistical bounds, include their joint failure probability once in the coverage budget. The count model must hold for the actually prepared probes.

For a change from the calibration observable $A_{\rm cal}$ to the target observable $A_{\rm tar}$ in the same input frame, a bound $\|A_{\rm tar}-A_{\rm cal}\|_\infty\le\delta$ implies $|\Tr[(A_{\rm tar}-A_{\rm cal})\sigma]|\le\delta$ for every real state. An interval containing the calibration responses therefore gives the target-background interval $[m^{\rm L}-\delta,M^{\rm U}+\delta]\cap[-1,1]$. This argument controls calibration transfer. The target interval must separately cover the mean of the target data.

To calibrate both transverse quadratures, take $m=d(d+1)/2$ linearly independent real probes.

Their matrix of overlaps $\mathsf G_{\alpha\beta}=\Tr(\sigma_\alpha\sigma_\beta)$ defines reconstruction operators through trace duality~\cite{Scott2006}
\begin{align*}
&R_\alpha=\sum_{\beta=1}^{m}(\mathsf G^{-1})_{\alpha\beta}\sigma_\beta,\\
&\Tr(R_\alpha\sigma_\beta)=\delta_{\alpha\beta}.
\end{align*}
Let $x_\alpha=\Tr[X\widetilde\Lambda(\sigma_\alpha)]$ and $y_\alpha=\Tr[Y\widetilde\Lambda(\sigma_\alpha)]$ be the probe means for the fixed readout $\widetilde\Lambda$. The output off-diagonal element on real inputs is reconstructed by
\begin{equation*}
M^{(+)}=\tfrac12\sum_{\alpha=1}^{m}(x_\alpha-iy_\alpha)R_\alpha=\sum_{j=1}^{J}\theta_jD_j,
\end{equation*}
where $J=2m$, the coordinates are $(x_\alpha,y_\alpha)$ and the corresponding reconstruction operators are $(R_\alpha/2,-iR_\alpha/2)$. It follows that $\epsilon_{\widetilde\Lambda}=2\sup\limits_{\sigma\in\F_\Theta}\{|\Tr(M^{(+)}\sigma)|\}$.

Estimate each coordinate by the sample mean $\widehat\theta_j$ of $n_j$ outcomes in $[-1,1]$, and write $\widehat M=\sum_j\widehat\theta_jD_j$. For positive $n_j$ and $0<\alpha_{\rm cal}<1$, simultaneous Hoeffding bounds~\cite{Hoeffding1963} give the radii
\begin{equation*}
\begin{aligned}
\delta_j&=\sqrt{2\log(2J/\alpha_{\rm cal})/n_j},\\
r_{\rm cal}&=\sum_j\delta_j\|D_j\|_\infty.
\end{aligned}
\end{equation*}
With probability at least $1-\alpha_{\rm cal}$, all coordinate errors are bounded by their respective $\delta_j$, and hence $\|M^{(+)}-\widehat M\|_\infty\le r_{\rm cal}$. The same radius bounds the error in every real-state expectation by trace duality. Thus,
\begin{equation*}
\epsilon_{\widetilde\Lambda}^{\rm U}
=\min\left\{1,2\sup\limits_{\sigma\in\F_\Theta}\{|\Tr(\widehat M\sigma)|\}+2r_{\rm cal}\right\}
\end{equation*}
is an upper confidence bound on the leakage. Twice the magnitude of the off-diagonal entry gives the qubit coherence robustness, which is at most one. The supremum can be evaluated by maximizing over phase the largest eigenvalue of $(e^{-i\varphi}\widehat M+e^{i\varphi}\widehat M^\dagger)/2$. This matrix is real symmetric because it is a real linear combination of the $R_\alpha$, each of which is real symmetric in the declared $\Theta$-real basis. Numerical evaluation must bound this phase maximum from above to preserve coverage.

For the target, simultaneous intervals $I_X,I_Y$ with total failure probability $\alpha_{\rm obs}$ give
\begin{equation*}
C_{\rm obs}^{\rm L}=\min\{1,\sqrt{\operatorname{dist}(0,I_X)^2+\operatorname{dist}(0,I_Y)^2}\}.
\end{equation*}
Here $\operatorname{dist}(0,I)$ is the smallest absolute value in $I$. When both intervals contain their true means, this expression bounds output coherence from below~\cite{ChristandlRenner2012,Wang2019Confidence}. For several targets, the individual failure budgets are assigned before sampling and sum to $\alpha_{\rm obs}$.

Combining this target bound with the calibrated leakage extends Proposition~\ref{prop:finite_data_validity} to full transverse coherence. If $C_m^{\rm L}$ jointly lower-bounds $C_R^{(2)}[\widetilde\Lambda(\rho_m)]$ for $M$ prespecified targets, Proposition~\ref{prop:leakage_bound} gives $\R_\Theta(\rho_m)\ge[C_m^{\rm L}-\epsilon_{\widetilde\Lambda}^{\rm U}]_+$ for all of them with probability at least $1-\alpha_{\rm obs}-\alpha_{\rm cal}$. The budgets must sum to less than one, with shared calibration counted once. For a single fixed quadrature such as $X$, Eq.~\eqref{eq:physical_certificate} uses the corresponding signed endpoints.

\section{Simulation details}
\label{app:noisy_methods}

\subsection{Shot allocation}
\label{app:interval_allocation}

We prove Proposition~\ref{prop:matrix_calibration} using the pure probes~\eqref{eq:pure_probe_frame} and error matrix~\eqref{eq:interval_matrices}.
\begin{proof}
The probe means satisfy $(A_+)_{ii}=\mu_i$ and $(A_+)_{ij}=\mu_{ij}-(\mu_i+\mu_j)/2$. When all probe intervals contain their true means, $|(A_+-\widehat A)_{ij}|\le E_{ij}$. Bounding each matrix entry then gives
\begin{equation*}
\begin{aligned}
|(A_+-\widehat A)v|&\le E|v|,\\
\|A_+-\widehat A\|_\infty&\le\|E\|_\infty.
\end{aligned}
\end{equation*} \textcolor{black}{Since $E$ is symmetric and entrywise nonnegative, its operator norm is $r_E=\lambda_{\max}(E)$. The variational bounds for the extreme eigenvalues give $\lambda_{\min}(A_+)\ge\lambda_{\min}(\widehat A)-r_E$ and $\lambda_{\max}(A_+)\le\lambda_{\max}(\widehat A)+r_E$. Intersecting with $[-1,1]$ preserves coverage because $A_+$ is a contraction. Proposition~\ref{prop:finite_data_validity} then gives the certificate.}
\end{proof}

For comparison, propagating probe errors separately uses the trace-dual reconstruction operators
\begin{align*}
D_i&=|i\rangle\langle i|-\frac12\sum_{j\ne i}
\bigl(|i\rangle\langle j|+|j\rangle\langle i|\bigr),\\
D_{ij}&=|i\rangle\langle j|+|j\rangle\langle i|,
\end{align*}
with norms $(1+\sqrt d)/2$ and one, respectively. Using a single index for all probes and writing $|D_j|_{\rm ent}$ for entrywise absolute values, we have $E=\sum_jr_j|D_j|_{\rm ent}$ and $\||D_j|_{\rm ent}\|_\infty=\|D_j\|_\infty$. Adding the individual error bounds therefore gives a radius at least as large as the matrix radius. For equal half-widths $r$,
\begin{equation*}
R_{\rm mat}=(2d-1)r,~~
R_{\rm tri}=\frac{d(d+\sqrt d)}2r.
\end{equation*}
At $d=4$, these are $7r$ and $12r$ for identical probes and intervals. Since Hoeffding widths scale as the inverse square root of the shot count, the sufficient calibration budgets for a common radius are in the ratio $49/144$. This compares sufficient Hoeffding budgets; it establishes neither a measured saving for Clopper--Pearson intervals nor worst-case optimality.

For shot allocation, Hoeffding's inequality gives the half-width $\sqrt{2L_{\rm cal}/n_j}$ at $n_j$ shots, with $L_{\rm cal}=\log(2m/\alpha_{\rm cal})$ and $m=d(d+1)/2$~\cite{Hoeffding1963}. Here $m$ counts the probe means for one binary setting. Joint calibration of both transverse quadratures uses $J=2m$ means under the same failure budget, giving the Hoeffding logarithm $\log(2J/\alpha_{\rm cal})$ in Appendix~\ref{app:calibration_finite_data}. The width is independent of the detector means. With equal allocation, $O[d^4\log(d/\alpha_{\rm cal})/\eta^2]$ calibration shots suffice for radius $\eta$.

Allowing unequal allocation, let $n_D$ and $n_P$ be the shots per basis and pair probe, respectively, and $p=d(d-1)/2$. The error matrix constructed from untruncated Hoeffding widths has constant row sum, giving
\begin{equation*}
\begin{aligned}
R_{\rm cal}&=\sqrt{2L_{\rm cal}}
\left(\frac d{\sqrt{n_D}}+\frac{d-1}{\sqrt{n_P}}\right),\\
B_{\rm cal}&=d n_D+p n_P.
\end{aligned}
\end{equation*}
Minimizing this uncertainty at fixed $B_{\rm cal}$ while allowing noninteger counts gives $n_D/n_P=(d/2)^{2/3}$. At $d=4$, this reduces the radius by $1.97\%$ relative to equal probe counts.

The certified gap can shrink by a contribution from either the target interval or the background interval. We thus minimize the sum $F=R_{\rm cal}+b_t$ of the planning radii. Here $L_t=\log(2/\alpha_{\rm obs})$, $b_t=\sqrt{2L_t/n_t}$, and $d n_D+p n_P+n_t=N$. Define
$w_D=L_{\rm cal}^{1/3}$, $w_P=(2/d)^{2/3}L_{\rm cal}^{1/3}$, $w_t=L_t^{1/3}$ and $Z=d w_D+p w_P+w_t$.
The continuous optimum is $(n_D,n_P,n_t)=N(w_D,w_P,w_t)/Z$, with $F_{\min}=\sqrt{2/N}\,Z^{3/2}$. For $d=4$ and failure budgets $\alpha_{\rm cal}=\alpha_{\rm obs}=0.025$, the target fraction is $0.100445$. We round the allocation to integer shot counts preserving the total $N$. We use those counts in the Clopper--Pearson construction, whose widths also depend on the observed outcomes.

To relate the required budget to the desired accuracy, let $\Delta$ be the distance of the exact target mean $\Tr(A\rho)$ to $[m_A,M_A]$. For Hoeffding intervals centered on the sample means, simultaneous coverage ensures that the background endpoints used in the certificate lie at most $2R_{\rm cal}$ outward from the true endpoints. The corresponding target endpoints lie at most $2b_t$ away from its true mean. Hence
\begin{equation*}
\widehat L_X\ge[\Delta-2R_{\rm cal}-2b_t]_+.
\end{equation*}
The continuous allocation gives $\widehat L_X\ge[\Delta-\eta]_+$ whenever $N\ge8Z^3/\eta^2$, with the actual radii checked after rounding.

\subsection{Noise and sampling}
\label{app:circuit_sampling}
Both readout paths measure $\cos\delta\,Y+\sin\delta\,X$ on $A$ and $Z$ on $B$. Independent assignment flips occur with probabilities $f_A$ and $f_B$, followed by a parity flip with probability $f_q$. Direct readout records this noisy parity. The pointer path instead uses it to prepare $|q_X\rangle$ and then applies, in order, $R_z(\delta_o)$, depolarization $(1-p_{\rm dep})\tau+p_{\rm dep}I_2/2$, and amplitude damping with Kraus operators $\operatorname{diag}(1,\sqrt{1-\gamma})$ and $\sqrt\gamma|0\rangle\langle1|$. The final $X$ detector assigns $+\to-$ with probability $e_0$ and $-\to+$ with probability $e_1$.

Propagating these operations gives the gain and offset in equation~\eqref{eq:noisy_observable} as
\begin{align*}
g_d&=(1-2f_A)(1-2f_B)(1-2f_q),\\
g_p&=g_d(1-p_{\rm dep})\sqrt{1-\gamma}(1-e_0-e_1)\cos\delta_o,\\
b_d&=0,\qquad b_p=e_1-e_0.
\end{align*}
A sign flip with probability $f$ multiplies the mean by $1-2f$. In $g_p$, the output phase projects onto $X$ and the two channels attenuate transverse coherence. Final assignment maps a mean $x$ to $(1-e_0-e_1)x+(e_1-e_0)$. The gain and offset set the Born probabilities for sampling.

Scale all angles and probabilities in table~\ref{tab:noise_roles} by $s$. Exact curves use 41 equally spaced points in $[0,2]$ and finite-sample tests use $s=0,1,2$. The blind control in Eq.~\eqref{eq:noisy_controls} has zero exact corrected response on this trajectory because its odd component has no overlap with the measured odd term. Other odd terms can lift this blindness.

For each measurement with two outcomes, $k$ positive outcomes in $n$ trials give the two-sided Clopper--Pearson interval~\cite{ClopperPearson1934}
\begin{equation*}
\begin{aligned}
p_L&=B^{-1}_{a/2}(k,n-k+1),\\
p_U&=B^{-1}_{1-a/2}(k+1,n-k),
\end{aligned}
\end{equation*}
where $a$ is the failure budget and $B^{-1}_u$ denotes a beta quantile. The boundary values are $p_L=0$ when $k=0$ and $p_U=1$ when $k=n$. Transforming to the mean gives $[2p_L-1,2p_U-1]$. We assign $a=\alpha_{\rm cal}/m$ to each probe and $a=\alpha_{\rm obs}$ to the target, with $\alpha_{\rm cal}=\alpha_{\rm obs}=0.025$. These binomial intervals require the conditional independence and constant success probability within each setting specified in appendix~\ref{app:models_coverage}.

For the two-probe calibration of Sec.~\ref{sec:real_state_calibration}, each probe interval receives failure probability $\alpha_{\rm cal}/2$. The complete design uses the ten probes in equation~\eqref{eq:pure_probe_frame}. Both designs use their declared probe density matrices in the nominal study.

The nominal grid crosses three noise scales, two paths, four allocations, seven budgets ($2{,}200$, $6{,}600$, $22{,}000$, $66{,}000$, $220{,}000$, $660{,}000$, and $2{,}200{,}000$ input copies), and three states (504 conditions, 5000 repetitions each). Calibration and target counts are independently resampled from the Born probabilities, with equal budgets except for the joint allocation. The Aer~\cite{Qiskit2024} cross-check uses 36 dynamic circuits at $s=1$ with $10^5$ shots each, using conventional trajectories with shot branching disabled. The 3.6 million Aer shots compare exact and sampled means, separate from the 2.52 million binomial repetitions.

We report joint coverage of probe and target means, coverage of true robustness by the lower bound, and positive certificates. A valid lower bound can occur even when a component interval misses its mean. A positive certificate for a real control is false. Analytical confidence applies to each prespecified condition. The Monte Carlo intervals quantify frequency uncertainty across 5000 repetitions. Budgets count input copies. Gate counts, preparation costs and elapsed time are separate resources.

\subsection{Stress-test specifications}
\label{app:stress}
Let $A_0$ be the nominal pointer observable at $s=1$, with offset $b$ and $Y\otimes Z$ and $X\otimes Z$ coefficients $a$ and $c>0$. Allocate $1.1\times10^6$ copies to each block, dividing the calibration shots equally among the active probes. For each parameter value, sample binomial counts with fixed within-setting probabilities and use the failure budgets in appendix~\ref{app:circuit_sampling}. Analyses with and without tolerances use the same counts.

\emph{Detector mismatch.} Both blocks use $A_\varepsilon=(1-\varepsilon)A_0+\varepsilon Y\otimes Y$. This is a mixture of two binary measurements, with $Y\otimes Y$ chosen with probability $\varepsilon$. The real part has coefficients $(1-\varepsilon)b$, $(1-\varepsilon)c$ and $\varepsilon$ on $I_4$, $X\otimes Z$ and $Y\otimes Y$, respectively. Because the two Pauli products commute, $\rho_{\rm ctrl}$ attains the lower endpoint $(1-\varepsilon)(b-c)-\varepsilon$. The two-probe model instead assigns the lower endpoint $(1-\varepsilon)(b-c)$ from its exact means. On $\rho_{\rm tar}$, the $Y\otimes Y$ expectation is zero and the odd signal is reduced by $1-\varepsilon$, while the true upper endpoint increases by $\varepsilon$ relative to the scaled nominal one. The exact target gap is $[(1-\varepsilon)L_{\infty,0}-\varepsilon]_+$, with the nominal pointer gap $L_{\infty,0}=0.3369$ to four decimals. The scan uses $\varepsilon\in\{0,0.01,0.02,0.04,0.06,0.08,0.10\}$.

\emph{Probe preparation.} We change only the probes to $\widetilde\sigma_j=(1-p)\sigma_j+pI_4/4$. Their detector means become $b+(1-p)[\Tr(A_0\sigma_j)-b]$. The identity part is unchanged, while the traceless response inferred from these means is smaller by the factor $1-p$ if they are interpreted using the nominal probe states. The unchanged real control still responds with $b-c$, which is $pc$ below the inferred lower endpoint even with exact probe means. For the tolerance analysis we use the common trace-norm bound $\eta=3p/2$ for all probes, obtained from the eigenvalues of $\sigma_j-I_4/4$ for a pure $\sigma_j$. Enlarging every probe interval by $\eta$ and clipping to $[-1,1]$ increases the diagonal entries of $E$ by at most $\eta$ and the off-diagonal entries by at most $2\eta$. In four dimensions each row sum of $E$ increases by at most $7\eta$, which also bounds the increase in its spectral radius. We test $p\in\{0,0.005,0.01,0.02,0.035,0.05,0.30,0.45,0.60\}$.

\emph{Drift.} The calibration observable is $A_0$, and the target observable is $(1-\tau)A_0-\tau I_4$. Replacing the nominal outcome by $-1$ with probability $\tau$ shifts the mean by $-\tau(1+\mu_0)$ and changes the observable by $-\tau(I_4+A_0)$. Since $A_0$ is a contraction, the operator-norm change is at most $2\tau$. We expand both calibration endpoints by this worst-case margin before applying Eq.~\eqref{eq:physical_certificate}. The nominal and expanded analyses use the same counts at $\tau\in\{0,0.01,0.02,0.03,0.04,0.05,0.06,0.08,0.10,0.12\}$. Both blocks are stationary. The margin bounds transfer error between blocks.

\end{document}